\documentclass[conference,letterpaper]{IEEEtran}

\usepackage[utf8]{inputenc} 
\usepackage[T1]{fontenc}
\usepackage{url}
\usepackage{ifthen}
\usepackage{cite}
\usepackage[cmex10]{amsmath}

\usepackage{graphicx} 
\usepackage{amsfonts}
\usepackage{amssymb}
\usepackage{amsthm}
\usepackage{amsmath}
\usepackage{algorithm}
\usepackage{algorithmic}
\usepackage{xcolor}
\usepackage{url}
\usepackage{booktabs}
\usepackage{enumitem}
\usepackage{float}
\usepackage[hidelinks]{hyperref}

\usepackage{amsmath,amssymb,graphicx}
\usepackage{tikz}
\usetikzlibrary{arrows.meta}

\newcommand{\one}{\mathbf 1}
\newcommand{\zero}{\mathbf 0}

\newcommand{\Ckey}{C_{\mathrm{conf}}}

\newcommand{\ket}[1]{\lvert #1\rangle}
\newcommand{\bra}[1]{\langle #1\rvert}

\theoremstyle{plain}
\newtheorem{theorem}{Theorem}
\newtheorem{lemma}{Lemma}
\newtheorem{corollary}{Corollary}

\theoremstyle{definition}

\newtheorem{remark}{Remark}

\usepackage{todonotes}

\begin{document}

\title{A Zero-Sum Characterization of Conference Key Distillation from Stabilizer Codes} 

\author{\IEEEauthorblockN{Daniel Alabi$^1$, Lav R. Varshney$^2$}
\IEEEauthorblockA{$^1$University of Illinois at Urbana-Champaign, \quad $^2$Stony Brook University\\
$^1$alabid@illinois.edu, \quad $^2$lav.varshney@stonybrook.edu}
}

\maketitle

\begin{abstract}
We connect conference key distillation from stabilizer codes
to zero-sum combinatorics, resolving two conjectures of
Makuta, Kuzaka, and Augusiak on genuinely entangled
stabilizer subspaces. For normalized projectors of
pure distance-two quantum maximum distance separable (MDS) stabilizer codes of prime local dimension, we
characterize positive conference key capacity through
zero-sum subsets and construct an explicit local Greenberger--Horne--Zeilinger (GHZ)
distillation protocol. We derive a sharp existence
threshold and show that neither code parameters nor
subsystem entropies determine key distillability. For
products of such sources, we derive an exact activation
criterion and achievable rates governed by commutation
rank, with deterministic GHZ extraction in the full-rank
case. Remarkably, three sources with zero individual and
pairwise key capacity jointly yield a perfect qutrit GHZ
state.
\end{abstract}

\section{Introduction}

Quantum error-correcting codes protect quantum information
against errors and enable the recovery of encoded information
from physical subsystems~\cite{Lidar_Brun_2013,NC00}. 
\emph{Can these codes also
serve as a source of shared secret keys among spatially separated
parties?} Unlike a quantum decoder, which may jointly process
physical subsystems, parties seeking to establish a conference
key are restricted to local quantum operations and public
classical communication~\cite{NC00,KSV02,salek2025}. Moreover, the
resulting key must remain secret from an eavesdropper who may
hold a purification of their shared state. We consider the
maximally mixed state on a quantum code space, which captures
the correlations intrinsic to the code without privileging a
particular encoded state.

A natural starting point is to understand the multipartite
entanglement structure of quantum code spaces. A subspace is
\emph{genuinely entangled} if every nonzero vector in it is
entangled across every nontrivial bipartition.
Makuta, Kuzaka, and Augusiak~\cite{mka2023}
characterized genuine entanglement in stabilizer subspaces
through the local commutation relations of their stabilizer
generators. Although these generators commute globally, their
restrictions to individual subsystems might not commute~\cite{wang2007,makuta2025}.
They posed two conjectures concerning the minimum dimension
of the resulting commutation space and the maximum dimension
of a genuinely entangled stabilizer subspace~\cite{mka2023,makuta2021}.
Specifically, for $n$ systems of prime local dimension $p$,
they conjectured that genuine entanglement requires
$$\dim \mathcal{K}(S) \geq
    \left\lceil \tfrac{n-1}{p-1} \right\rceil,$$
where $\mathcal{K}(S)$ is the space spanned by the local commutation
vectors of the stabilizer generators. This would imply that
the maximum dimension of a genuinely entangled stabilizer
subspace is $p^{n-s_{\min}}$, where
$s_{\min} =
    \left\lceil
    \tfrac{1}{2}\left(1+\sqrt{1+8\left\lceil
    \tfrac{n-1}{p-1}\right\rceil}\right)
    \right\rceil.$
Although~\cite{mka2023} constructed subspaces attaining
this dimension, their optimality remained conjectural.
We derive these bounds by connecting local stabilizer
commutation relations to classical zero-sum combinatorics
over finite fields~\cite{olson1969}.

Beyond these structural questions, we ask whether genuine
entanglement of a stabilizer subspace has operational
consequences for conference key distillation.
A fundamental resource for multipartite quantum cryptography
is the Greenberger--Horne--Zeilinger (GHZ) state
$\ket{\mathrm{GHZ}_2}
    = \frac{\ket{0}^{\otimes n}+\ket{1}^{\otimes n}}
    {\sqrt{2}}.$
GHZ states generalize bipartite Bell states to multiple
parties~\cite{NC00,KSV02}. Measuring a pure GHZ state locally in the
computational basis produces a uniformly random bit shared
by all parties and independent of any external system.
Consequently, distilling GHZ states from a shared quantum
source is a sufficient means of establishing a conference
key~\cite{salek2025}. However, the relationship between
multipartite entanglement and key distillability is subtle.
Although entanglement across every nontrivial bipartition
is necessary for positive conference key capacity, genuine
multipartite entanglement is not necessary in
general~\cite{carrara2021}. Further, secret keys
can be distilled even from states with zero distillable
bipartite entanglement~\cite{horodecki2005}.

Here, we provide an exact connection between
these notions for normalized projectors onto 
pure distance-two quantum maximum distance separable (MDS) stabilizer codes of prime local dimension.
We show that positive conference key capacity, positive
GHZ distillation rate, and entanglement across every
nontrivial bipartition are equivalent for this family.
This equivalence connects seemingly disparate problems in
zero-sum combinatorics, quantum error correction, multipartite
entanglement distillation, and key agreement.

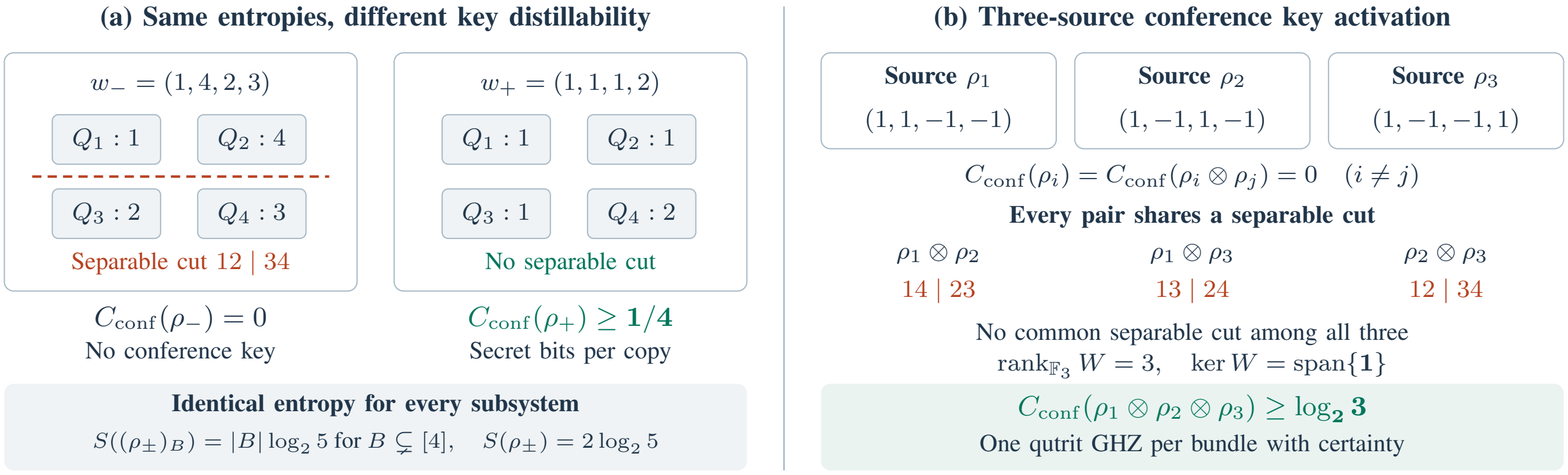
\begin{figure*}[t]
\centering
\begin{tikzpicture}[
    x=1bp, y=1bp,
    font=\fontsize{8}{9}\selectfont,
    text=figblue,
    source/.style={
        draw=figborder,
        fill=white,
        rounded corners=3bp,
        line width=0.4pt
    },
    terminal/.style={
        draw=figborder,
        fill=figgray,
        rounded corners=2bp,
        minimum width=35bp,
        minimum height=16bp,
        inner sep=1bp,
        line width=0.4pt
    }
]

\definecolor{figblue}{HTML}{20354A}
\definecolor{figborder}{HTML}{A9BAC7}
\definecolor{figgray}{HTML}{EFF3F5}
\definecolor{figgreen}{HTML}{00765B}
\definecolor{figred}{HTML}{B64220}
\definecolor{figlightgreen}{HTML}{EAF3F0}

\path[use as bounding box] (0,0) rectangle (504,150);

\draw[figborder, line width=0.5pt] (252,0) -- (252,150);


\node[font=\fontsize{9}{10}\selectfont\bfseries]
    at (120,146)
    {(a) Same entropies, different key distillability};

\draw[source] (0,58) rectangle (114,135);

\node at (57,125) {$w_-=(1,4,2,3)$};

\node[terminal] at (33,107) {$Q_1:1$};
\node[terminal] at (80,107) {$Q_2:4$};
\node[terminal] at (33,83)  {$Q_3:2$};
\node[terminal] at (80,83)  {$Q_4:3$};

\draw[figred, densely dashed, line width=0.8pt]
    (9,95) -- (105,95);

\node[text=figred] at (57,67)
    {Separable cut $12\mid34$};

\node[font=\fontsize{9}{10}\selectfont]
    at (57,49)
    {$C_{\mathrm{conf}}(\rho_-)=0$};

\node at (57,38) {No conference key};

\draw[source] (126,58) rectangle (240,135);

\node at (183,125) {$w_+=(1,1,1,2)$};

\node[terminal] at (159,107) {$Q_1:1$};
\node[terminal] at (206,107) {$Q_2:1$};
\node[terminal] at (159,83)  {$Q_3:1$};
\node[terminal] at (206,83)  {$Q_4:2$};

\node[text=figgreen] at (183,67)
    {No separable cut};

\node[text=figgreen,
      font=\fontsize{9}{10}\selectfont]
    at (183,49)
    {$C_{\mathrm{conf}}(\rho_+)\geq\mathbf{1/4}$};

\node at (183,38) {Secret bits per copy};

\fill[figgray, rounded corners=3bp]
    (0,0) rectangle (240,28);

\node[font=\fontsize{8}{9}\selectfont\bfseries]
    at (120,21)
    {Identical entropy for every subsystem};

\node[font=\fontsize{7.5}{9}\selectfont]
    at (120,9)
    {$S((\rho_\pm)_B)=|B|\log_2 5
      \text{ for }B\subsetneq[4],\quad
      S(\rho_\pm)=2\log_2 5$};


\node[font=\fontsize{9}{10}\selectfont\bfseries]
    at (384,146)
    {(b) Three-source conference key activation};

\draw[source] (264,104) rectangle (340,135);
\draw[source] (346,104) rectangle (422,135);
\draw[source] (428,104) rectangle (504,135);

\node[font=\fontsize{8}{9}\selectfont\bfseries]
    at (302,127) {Source $\rho_1$};
\node at (302,113) {$(1,1,-1,-1)$};

\node[font=\fontsize{8}{9}\selectfont\bfseries]
    at (384,127) {Source $\rho_2$};
\node at (384,113) {$(1,-1,1,-1)$};

\node[font=\fontsize{8}{9}\selectfont\bfseries]
    at (466,127) {Source $\rho_3$};
\node at (466,113) {$(1,-1,-1,1)$};

\node[font=\fontsize{8.5}{10}\selectfont]
    at (384,95)
    {$C_{\mathrm{conf}}(\rho_i)=
      C_{\mathrm{conf}}(\rho_i\otimes\rho_j)=0
      \quad(i\neq j)$};

\node[font=\fontsize{8}{9}\selectfont\bfseries]
    at (384,82)
    {Every pair shares a separable cut};

\foreach \xx/\pairi/\pairj/\cut in {
    302/1/2/{14\mid23},
    384/1/3/{13\mid24},
    466/2/3/{12\mid34}
}{
    \node at (\xx,70)
        {$\rho_{\pairi}\otimes\rho_{\pairj}$};

    \node[text=figred] at (\xx,58)
        {$\cut$};
}

\node at (384,44)
    {No common separable cut among all three};

\node at (384,34)
    {$\operatorname{rank}_{\mathbb F_3}W=3,\quad
      \ker W=\operatorname{span}\{\mathbf{1}\}$};

\fill[figlightgreen, rounded corners=3bp]
    (264,0) rectangle (504,28);

\node[text=figgreen,
      font=\fontsize{9}{10}\selectfont]
    at (384,20)
    {$C_{\mathrm{conf}}
      (\rho_1\otimes\rho_2\otimes\rho_3)
      \geq\mathbf{\log_2 3}$};

\node at (384,8)
    {One qutrit GHZ per bundle with certainty};

\end{tikzpicture}

\caption{\textbf{Conference Key Distillation Beyond Code
Parameters and Entropy.}
For any state $\rho$, $\Ckey(\rho)$ is the conference key capacity and $S(\rho)$ is the Von Neumann entropy.
(a) The normalized projectors of two pure $[[4,2,2]]_5$
codes have identical subsystem entropies but different
conference key distillability. The dashed line marks a
separable bipartition.
(b) Three sources from pure $[[4,2,2]]_3$ codes have zero
individual and pairwise conference key capacity, yet jointly
yield a pure qutrit GHZ state with certainty, achieving at
least $\log_2 3$ secret bits per three-source bundle.
All displayed positive rates are achievable lower bounds.}
\label{fig:key-beyond-entropy}
\end{figure*}

\subsection{Contributions}

\begin{enumerate}

\item \textbf{Resolution of two conjectures on genuinely
entangled stabilizer subspaces.}
Applying Olson's zero-sum theorem~\cite{olson1969}
to local commutation vectors, we prove the commutation-rank
bound conjectured in~\cite{mka2023} (concurrently and
independently proven in~\cite{omega2026}).
Together with their construction, this determines the
maximum dimension of genuinely entangled stabilizer
subspaces for prime local dimensions and yields necessary
conditions for positive conference key capacity
(Thm.~\ref{thm:rank}, Cor.~\ref{cor:dim}, Cor.~\ref{cor:key}).

\item \textbf{A zero-sum characterization of key distillability.}
For normalized projectors of pure $[[n,n-2,2]]_p$
stabilizer codes ($p$ prime, $n\geq3$), conference key
capacity is positive exactly when no nonempty proper
subset of weights sums to zero in $\mathbb{F}_p$.
Local GHZ distillation achieves at least $2^{2-n}$ secret
bits per copy (Thm.~\ref{thm:key}). Positive-capacity sources exist
precisely when $n\leq p$ (Cor.~\ref{cor:threshold}). Neither code parameters
nor complete subsystem entropy profiles determine key
distillability (Fig.~\ref{fig:key-beyond-entropy}(a)).

\item \textbf{An exact key activation criterion.}
Products of such sources have positive capacity exactly
when they share no common separable bipartition, achieving
at least $2^{1-n+r}$ secret bits per bundle, where $r$ is
rank of the weight vectors. When $r=n-1$, deterministic
$p$-dimensional GHZ extraction yields $\log_2 p$ secret
bits per bundle (Thm.~\ref{thm:activation}). Three sources with zero individual and pairwise capacity can thus jointly yield
a perfect qutrit GHZ state (Fig.~\ref{fig:key-beyond-entropy}(b)).

\end{enumerate}

\subsection{Related Work}

\paragraph{Classical secret-key agreement}
Information-theoretic secrecy has its foundations in Shannon's theory of secrecy systems~\cite{shannon1949}, the wiretap channel~\cite{wyner1975}, and broadcast channels with confidential messages~\cite{csiszar1978}. Maurer~\cite{maurer1993} and Ahlswede and Csisz\'ar~\cite{ahlswede1993} subsequently showed that parties observing correlated random variables can agree on a secret key through public discussion. Extensions to multiple terminals revealed connections between secret-key capacity, information measures, and the communication needed for all parties to reconstruct their collective observations~\cite{csiszar2004,chan2015}. We study a quantum counterpart of this source model, in which the parties share a correlated quantum state and an eavesdropper holds its purification.

\paragraph{Error-correcting codes and secrecy} 
Error-correcting codes provide a natural means of distributing and exploiting correlations for cryptographic purposes~\cite{Alabi26}. Reed–Solomon codes~\cite{reed1960}, for example, underpin classical threshold secret-sharing schemes~\cite{shamir1979,mceliece1981}. More recent
works connect MDS codes to extremal multivariate information measures~\cite{reing2020,kim2026}. Quantum secret sharing~\cite{cleve1999,gottesman2000}, the stabilizer formalism~\cite{hostens2005}, and the study of quantum MDS codes and their entropy profiles~\cite{huber2020,grassl2022,sun2025} provide analogous connections between coding, correlations, and secrecy in quantum systems. Here, we ask a different question: \emph{when can the normalized projector onto a quantum code space itself serve as a source of shared secret keys?} We show that neither the code parameters nor even the entropies of all subsystems suffice to answer this question.

\paragraph{Quantum conference key distillation}
The relationship between quantum entanglement and secret-key agreement is subtle. Secret keys can be distilled from bound entangled states~\cite{horodecki2005}, and genuine multipartite entanglement is not necessary for secure conference key agreement~\cite{carrara2021}. General protocols for conference key and multipartite entanglement distillation have been developed~\cite{salek2025}, while squashed entanglement and its extensions provide upper bounds on distillable keys~\cite{christandl2004,yang2009,wilde2016}. For the family of distance-two stabilizer codes considered here, we show an exact connection between entanglement and secrecy: a positive conference key rate is achievable if and only if the normalized code-space projector is entangled across every nontrivial bipartition. Finally, motivated by earlier work on unlockable bound entanglement~\cite{smolin2001} and superactivation~\cite{shor2003}, we characterize when combining individually zero-capacity sources enables conference key agreement. For our family, the precise obstruction is the existence of a bipartition across which every source is separable.

\section{Model and Preliminaries}

Consider $n\geq 2$ terminals sharing independent copies of a
quantum state $\rho$, with an eavesdropper (Eve) holding its
purification. The terminals may perform local quantum operations
and communicate over an authenticated public classical channel.
They have no additional shared entanglement or private channels.
All logarithms are base two.

A protocol on $m$ copies of $\rho$ produces a public transcript
$F$ and classical keys $K_1,\ldots,K_n\in[M_m]$. Let $\omega$
denote the resulting state. The protocol error, which captures
both key agreement and secrecy, is
\begin{equation}
    \frac{1}{2}
    \left\|
        \omega_{K_{[n]}FE^m}
        -\kappa_{K_{[n]}}^{(M_m)}\otimes\omega_{FE^m}
    \right\|_1,
    \label{eq:security}
\end{equation}
where
$\kappa^{(M)}=M^{-1}\sum_{z=1}^{M}
\ket{z}\!\bra{z}^{\otimes n}$
represents a uniformly random key shared by all terminals.
The \emph{conference key capacity} $C_{\mathrm{conf}}(\rho)$
is the supremum of achievable rates
$\liminf_{m\to\infty}m^{-1}\log M_m,$
over protocols with vanishing error.
Let $D_{\mathrm{GHZ}_2}(\rho)$ denote the asymptotic rate of
qubit GHZ distillation under local operations and classical
communication. Then
\begin{equation}
    D_{\mathrm{GHZ}_2}(\rho)
    \leq C_{\mathrm{conf}}(\rho),
    \label{eq:ghzkey}
\end{equation}
since measuring a pure GHZ state in the computational basis
yields one shared secret bit independent of any eavesdropper (Eve).
This implication also holds for approximate GHZ distillation.
If $\frac12\|\omega_A-\Phi_{\mathrm{GHZ}}\|_1
\leq\varepsilon$, where $\Phi_{\mathrm{GHZ}}$ is a pure
GHZ target, then the gentle measurement
lemma~\cite[Lem.~9.4.1]{wilde2017quantum}, contractivity
of trace distance, and the triangle inequality imply
$\frac12\|\omega_{AFE}
    -\Phi_{\mathrm{GHZ}}\otimes\omega_{FE}\|_1
    \leq 2\sqrt{\varepsilon}.$
Consequently, local computational-basis measurements yield
a conference key with vanishing correctness and secrecy
error as $\varepsilon\to 0$.

An $[[n,k,d]]_p$ quantum code encodes $k$ logical $p$-dimensional
systems into $n$ physical $p$-dimensional systems and has minimum
distance $d$~\cite{Lidar_Brun_2013}. A quantum \emph{maximum distance separable} (MDS) code
attains the quantum Singleton bound with equality,
i.e., $k=n-2(d-1)$.
Let $p$ be prime and $\zeta=e^{2\pi i/p}$.
The generalized Pauli operators are defined by
$X\ket{x}=\ket{x+1}$ and
$Z\ket{x}=\zeta^x\ket{x}$ for $x\in\mathbb{F}_p$.
A stabilizer group $S$ is an abelian Pauli subgroup generated
by $s$ independent order-$p$ operators $g_1,\ldots,g_s$,
containing no nonidentity scalar.
Its code space $V$ is the common $+1$ eigenspace of its generators
and has dimension $p^{n-s}$.
We consider the maximally mixed state on $V$:
$\rho_S=\frac{P_V}{p^{n-s}}
    =p^{-n}\sum_{g\in S}g,$
where $P_V$ is the orthogonal projector onto $V$.

Although the generators commute globally, their restrictions
to individual terminals might not commute.
For each pair of generators, define their local commutation
exponents $c_{ab,i}\in\mathbb{F}_p$ by
\begin{equation}
    g_a^{(i)}g_b^{(i)}
    =\zeta^{c_{ab,i}}g_b^{(i)}g_a^{(i)},
    \qquad
    c_{ab}=(c_{ab,1},\ldots,c_{ab,n}),
    \label{eq:local-commutation}
\end{equation}
where $g_a^{(i)}$ denotes the restriction of $g_a$ to terminal $i$.
Define the \emph{commutation space}
$\mathcal{K}(S)=\operatorname{span}_{\mathbb{F}_p}
\{c_{ab}:a<b\}$, and let $r_c=\dim\mathcal{K}(S)$.
Let $M\in\mathbb{F}_p^{r_c\times n}$ be a matrix whose rows
form a basis of $\mathcal{K}(S)$.
This space is independent of the choice of generators by
bilinearity. Global commutativity implies $M\mathbf{1}=0$.

The following lemma combines the stabilizer entanglement
criterion of~\cite{mka2023}
with an extension of the separability argument of Wang and
Ying~\cite{wang2007} to 
general Pauli stabilizers.

\begin{lemma}[Stabilizer cut criterion]
\label{lem:cut}
For any $\emptyset\neq B\subsetneq[n]$, the following are
equivalent:
\begin{enumerate}
    \item $M\mathbf{1}_B=0$, where $\mathbf{1}_B$ is the
    indicator vector of $B$;
    \item $V$ contains a product vector across $B:\bar{B}$; and
    \item $\rho_S$ is separable across $B:\bar{B}$.
\end{enumerate}
Consequently, $V$ is genuinely entangled if and only if
\begin{equation}\label{eq:boolean}
\ker M\cap\{0,1\}^n=\{\zero,\one\}.
\end{equation}
If this condition fails, then $C_{\mathrm{conf}}(\rho_S)=0$.
\end{lemma}

\begin{IEEEproof}
By~\cite[Thm.~1, Cor.~1, and Lem.~1]{mka2023},
$M\mathbf{1}_B=0$ is equivalent to $V$ containing a product
vector across $B:\bar{B}$. In this case, the restricted
generators commute on each side of the cut. Simultaneously
diagonalizing these commuting unitaries on each side makes
$\rho_S$ diagonal in a product basis across $B:\bar{B}$,
hence separable, following the argument~\cite[Lem.~1]{wang2007}.
Conversely, separability of $\rho_S$ implies that its
range $V$ contains a product vector.
The Boolean kernel characterization follows immediately.
Finally, grouping the terminals on either side of a separable
bipartition reduces conference key distillation to bipartite
key distillation. Since separable states have zero distillable
key~\cite{wilde2016}, we obtain
$C_{\mathrm{conf}}(\rho_S)=0$.
\end{IEEEproof}

\section{Zero-Sum Bounds for Stabilizer Subspaces}

By Lem.~\ref{lem:cut}, genuine entanglement can be characterized by
the absence of nontrivial zero-sum subsets of the columns of
$M$. We first recall a classical zero-sum bound
that uses an elementary polynomial argument~\cite{olson1969}.

\begin{lemma}[Boolean kernel bound~{\cite[Eq.~1, Thm.~1]{olson1969}}]
Let $A\in\mathbb{F}_p^{r\times N}$, where $p$ is prime.
If $\ker A\cap\{0,1\}^N=\{\mathbf{0}\}$, then
$N\leq r(p-1)$.
\label{lem:zero}
\end{lemma}

\begin{theorem}[{\cite[Conj. 1]{mka2023}}]\label{thm:rank}
For a genuinely entangled stabilizer subspace on $n\geq 2$
systems of prime local dimension $p$,
\begin{equation}
    \dim\mathcal{K}(S)
    \geq \left\lceil\tfrac{n-1}{p-1}\right\rceil.
\end{equation}
\end{theorem}

\begin{IEEEproof}
Delete any column of $M$ to obtain
$A\in\mathbb{F}_p^{r_c\times(n-1)}$.
Any nonzero Boolean vector in $\ker A$, extended by a zero
at the deleted coordinate, would violate Lem.~\ref{lem:cut} (\eqref{eq:boolean}).
Thus, Lem.~\ref{lem:zero} gives $n-1\leq r_c(p-1)$.
Since $r_c=\dim\mathcal{K}(S)$, the result follows.
\end{IEEEproof}

The deletion removes the unavoidable zero sum of all
$n$ columns of $M$. The bound holds for every prime $p$
and was independently (and concurrently) shown in~\cite{omega2026}.

\begin{corollary}[{\cite[Conj. 2]{mka2023}}]\label{cor:dim}
Let
\begin{equation}
    u=\left\lceil\tfrac{n-1}{p-1}\right\rceil,
    \qquad
    s_{\min}=
    \left\lceil\tfrac{1+\sqrt{1+8u}}{2}\right\rceil.
\end{equation}
The maximum dimension of a genuinely entangled stabilizer
subspace on $n$ systems of prime local dimension $p$ is
$p^{n-s_{\min}}$.
\end{corollary}

\begin{IEEEproof}
For $s$ independent stabilizer generators,
$r_c\leq\binom{s}{2}$. Thm.~\ref{thm:rank} therefore implies
$\binom{s}{2}\geq u$, or equivalently $s\geq s_{\min}$.
Consequently, $\dim V=p^{n-s}\leq p^{n-s_{\min}}$.
The construction in~\cite[Appendix~C]{mka2023} attains this bound.
\end{IEEEproof}

The dimension bound also limits the ability of stabilizer
codes to support conference key distillation.

\begin{corollary}[Necessary condition for positive key capacity]\label{cor:key}
For any normalized stabilizer-code projector $\rho_S$
of prime local dimension $p$,
\begin{equation}
    n>1+(p-1)r_c
    \quad\Longrightarrow\quad
    C_{\mathrm{conf}}(\rho_S)=0.
\end{equation}
The same conclusion holds if
$n>1+(p-1)\binom{s}{2}$.
In particular, for a stabilizer quantum MDS code of distance
$d$, positive conference key capacity requires
$n\leq 1+(p-1)(d-1)(2d-3)$.
\end{corollary}

\begin{IEEEproof}
The first conclusion follows from the contrapositive of
Thm.~\ref{thm:rank} and Lem.~\ref{lem:cut}. The remaining bounds follow from
$r_c\leq\binom{s}{2}$ and the quantum Singleton equality
$s=2(d-1)$ for MDS codes.
\end{IEEEproof}

\begin{remark}
The conditions in Cor.~\ref{cor:key} are necessary but not sufficient
for positive conference key capacity. Indeed, the pure
$[[4,2,2]]_5$ code associated with $w=(1,4,2,3)$ in
Fig.~\ref{fig:key-beyond-entropy}(a) satisfies all these bounds, yet its normalized
projector is separable across the cut $12\mid34$ and
therefore has zero conference key capacity.
\end{remark}

\section{Key Distillability of Distance-Two Stabilizer Codes}

We consider pure $[[n,n-2,2]]_p$ stabilizer codes with $n\geq 3$.
Here, \emph{purity} means that every 
nonidentity weight-one Pauli
operator has zero compression to the code space.
The normalized code-space projector is a mixed state of
rank $p^{n-2}$.

\begin{lemma}[Two-generator normal form]\label{lem:normal}
Every such code is equivalent, under local Clifford operations,
to the code generated by
\begin{equation}\label{eq:normal}
    g=X^{\otimes n},
    \qquad
    h=\bigotimes_{i=1}^{n}Z^{w_i},
\end{equation}
where $w\in(\mathbb{F}_p^*)^n$ and $\sum_i w_i=0$.
Conversely, every such $w$ defines a pure $[[n,n-2,2]]_p$ code.
\end{lemma}

\begin{IEEEproof}
At each terminal $i$, let $u_i,v_i\in\mathbb{F}_p^2$
be the local exponent vectors of the two generators in
$(X,Z)$ coordinates. These vectors must be linearly
independent. Otherwise, a nonidentity weight-one Pauli
would commute with both generators and preserve the code
space, contradicting purity.

Let $A_i=(u_i\ v_i)$ be the matrix with columns $u_i$ and $v_i$,
and set $w_i=\det(A_i)\neq 0$. The linear map
\[
T_i=
\begin{pmatrix}
1 & 0\\
0 & w_i
\end{pmatrix}A_i^{-1}
\]
maps $u_i,v_i$ to $(1,0)^\top$ and $(0,w_i)^\top$,
respectively, and has determinant one. 
Hence, $T_i$ is symplectic and
can be implemented by a local Clifford operation~\cite{hostens2005}.
Any residual generator phases can be removed by local
Pauli conjugation. The generators therefore take the
form in~\eqref{eq:normal}.
Since $$XZ^{w_i}=\zeta^{-w_i}Z^{w_i}X,$$ the local
commutation vector is $-w$. Global commutativity thus
implies $\sum_i w_i=0$.

Conversely, these generators are independent and commute.
No nonidentity weight-one Pauli commutes with both, so the
code is pure and detects all weight-one errors. For distinct
$i,j$, the operator $Z_iZ_j^{-1}$ commutes with both
generators but is not a stabilizer, since every nonidentity
stabilizer has full support. Thus, the code has distance
exactly two.
\end{IEEEproof}

Let $\rho_w=p^{-n}\sum_{a,b\in\mathbb{F}_p}g^ah^b$
be the corresponding normalized projector, and define
\begin{equation}
    \mathcal{Z}(w)=
    \left\{
        \emptyset\neq B\subsetneq[n]:
        \sum_{i\in B}w_i=0
    \right\}.
\end{equation}
The commutation vector is $-w$, which has the same zero-sum
subsets as $w$. Hence, $\mathcal{Z}(w)$ identifies precisely
the separable bipartitions of $\rho_w$.

\begin{theorem}[Characterization of key distillability]
\label{thm:key}
The following are equivalent for $\rho_w$.
\begin{enumerate}
\item[(i)] $C_{\mathrm{conf}}(\rho_w)>0$.
\item[(ii)] $D_{\mathrm{GHZ}_2}(\rho_w)>0$.
\item[(iii)] $\rho_w$ is entangled across every nontrivial
bipartition.
\item[(iv)] $\mathcal Z(w)=\emptyset$.
\end{enumerate}
When they hold, $C_{\mathrm{conf}}(\rho_w)\geq
D_{\mathrm{GHZ}_2}(\rho_w)\geq 2^{2-n}$ per copy.
\end{theorem}

\begin{IEEEproof}
By Lem.~\ref{lem:cut}, (iii)$\Leftrightarrow$(iv) and
(i)$\Rightarrow$(iv). Also, by~\eqref{eq:ghzkey}, (ii)$\Rightarrow$(i).
We prove (iv)$\Rightarrow$(ii).

For a $k$-dimensional subspace $H\subseteq\mathbb{F}_p^n$
containing $\mathbf{1}$, define
\begin{equation}
\label{eq:ck-subspace}
    \sigma_H=p^{-k}\sum_{x\in H}\sum_{a\in\mathbb{F}_p}
    |x+a\mathbf{1}\rangle\langle x|.
\end{equation}
Expanding the stabilizer sum gives $\rho_w=\sigma_{w^\perp}$.
We construct a filter for any $H$ satisfying
$H\cap\{0,1\}^n=\{\mathbf{0},\mathbf{1}\}$, as $w^\perp$
does by (iv).

Choose $k$ coordinates on which $H$ projects bijectively
onto $\mathbb{F}_p^k$. Each corresponding terminal applies
the instrument $\{P_t/\sqrt{2}\}_{t\in\mathbb{F}_p}$, where
$P_t=|t\rangle\langle t|+|t+1\rangle\langle t+1|$ and
$\sum_tP_t=2I$. Their announced outcomes determine a unique
$c\in H$. Each remaining terminal $i$ measures
$\{P_{c_i},I-P_{c_i}\}$, retaining the state only if all
projections succeed.

The successful filter is
$F_c=2^{-k/2}\bigotimes_{i=1}^n P_{c_i}$.
Only strings $c+b$ with $b\in H\cap\{0,1\}^n$ survive.
By~\eqref{eq:ck-subspace}, all four entries of the surviving block on
$\{|c\rangle,|c+\mathbf{1}\rangle\}$ equal $2^{-k}p^{-k}$.
Thus,
$$F_c\sigma_H F_c^\dagger=2^{1-k}p^{-k}
|\psi_c\rangle\langle\psi_c|,$$ where
$|\psi_c\rangle=(|c\rangle+|c+\mathbf{1}\rangle)/\sqrt{2}$.
Summing over $p^k$ labels gives success probability $2^{1-k}$.

Local relabeling yields the same pure qubit GHZ state on
every successful branch, independent of the eavesdropper (Eve) conditioned
on the transcript. By the law of large numbers, any rate
$R<2^{1-k}$ is achievable with vanishing error by repeating
the filter independently and outputting dummy registers
when fewer than $\lfloor mR\rfloor$ trials succeed.
Taking $H=w^\perp$ gives $k=n-1$ and the claimed rate.
\end{IEEEproof}

\begin{corollary}[Sharp existence threshold]\label{cor:threshold}
For $n\geq3$, a normalized projector of a pure
$[[n,n-2,2]]_p$ stabilizer code with positive conference key
capacity exists if and only if $n\leq p$.
\end{corollary}

\begin{IEEEproof}
Necessity follows from Thm.~\ref{thm:rank} with $r_c=1$.
For $3\leq n\leq p$, choose
$w=(1,\ldots,1,p-n+1)$.
Its positive integer entries sum to $p$, so every nonempty
proper subset has a sum strictly between $0$ and $p$.
Thus, $\mathcal{Z}(w)=\emptyset$, and Thm.~\ref{thm:key} gives
positive conference key capacity.
\end{IEEEproof}

In particular, no normalized projector in this distance-two
qubit family supports a conference key shared by $n\geq3$
terminals. The distillation protocol uses general local
quantum instruments, which might not be stabilizer operations.

\section{Entropy Profiles and Conference Key Activation}

\subsection{Identical Entropies, Different Key Distillability}

For every admissible $w$, each nonidentity stabilizer element
$g^ah^b$ acts nontrivially on every terminal.
Tracing out any terminal therefore removes all nonidentity
terms in the stabilizer expansion.
Consequently, every proper marginal of $\rho_w$ is maximally
mixed, and
\begin{equation}\label{eq:entropies}
    S((\rho_w)_B)=
    \begin{cases}
        |B|\log p, & B\subsetneq[n],\\
        (n-2)\log p, & B=[n].
    \end{cases}
\end{equation}

Consider two weight vectors over $\mathbb{F}_5$:
$w_+=(1,1,1,2)$ and $w_-=(1,4,2,3)$.
Both define pure $[[4,2,2]]_5$ codes with identical subsystem
entropies. However, $w_+$ has no nonempty proper zero-sum
subset, whereas $w_-$ has the zero-sum subset $\{1,2\}$.
By Thm.~\ref{thm:key},
$C_{\mathrm{conf}}(\rho_{w_+})\geq \frac14,$
$C_{\mathrm{conf}}(\rho_{w_-})=0.$
Thus, neither code parameters nor the complete entropy profile
determines key distillability (Fig.~\ref{fig:key-beyond-entropy}(a)).

\subsection{Activation by Combining Sources}

Suppose the same $n$ terminals receive $L\geq1$ independent
sources from the above code family, all with prime local
dimension $p$. Each terminal may jointly process its $L$
local systems. Let $W\in\mathbb{F}_p^{L\times n}$ have rows
$w^{(1)},\ldots,w^{(L)}$.

\begin{theorem}[Conference key activation]
\label{thm:activation}
Let $\rho=\bigotimes_{j=1}^{L}\rho_{w^{(j)}}$ and
$r=\operatorname{rank}_{\mathbb{F}_p}W$. Then
\begin{equation}
\label{eq:ck-product}
    C_{\mathrm{conf}}(\rho)>0
    \iff
    \ker W\cap\{0,1\}^n=\{\mathbf{0},\mathbf{1}\}.
\end{equation}
Equivalently, capacity is positive exactly when the factors
have no common separable bipartition. In this case,
$$C_{\mathrm{conf}}(\rho)\geq D_{\mathrm{GHZ}_2}(\rho)
\geq 2^{1-n+r},$$ per bundle. If $r=n-1$, a $p$-dimensional
GHZ state is extracted deterministically, yielding
$C_{\mathrm{conf}}(\rho)\geq\log_2 p.$
\end{theorem}

\begin{IEEEproof}
If $W\mathbf{1}_B=0$ for $\emptyset\neq B\subsetneq[n]$,
every factor is separable across $B:\bar B$ by Lem.~\ref{lem:cut}.
Their product is therefore separable across this cut and
has zero conference key capacity.

Conversely, assume the kernel condition in~\eqref{eq:ck-product}.
Local coherent subtraction implements the basis map
\[
    |x^{(1)},\ldots,x^{(L)}\rangle
    \mapsto |x,d^{(2)},\ldots,d^{(L)}\rangle,
\]
where $x=x^{(1)}$ and $d^{(j)}=x^{(j)}-x$.
The terminals measure and broadcast only the differences.
Setting $d^{(1)}=0$, the remaining strings satisfy
\begin{equation}\label{eq:weights-dimensions}
    (Wx)_j=-w^{(j)}\cdot d^{(j)},\qquad j=1,\ldots,L.
\end{equation}
In the product expansion of~\eqref{eq:ck-subspace}, shifts by
$a_j\mathbf{1}$ change the differences by
$(a_j-a_1)\mathbf{1}$. Thus, measuring the differences
preserves precisely the common shifts $a_j=a_1$.
Subtracting a publicly chosen solution of~\eqref{eq:weights-dimensions} locally
translates the affine solution space to $\ker W$.
Since all surviving terms have equal coefficients,
the normalized state is $\sigma_{\ker W}$.

The filter from Thm.~\ref{thm:key} with $k=n-r$ succeeds with
probability $2^{1-n+r}$, proving the general rate.
If $r=n-1$, then
$\ker W=\operatorname{span}_{\mathbb{F}_p}\{\mathbf{1}\}$
and~\eqref{eq:ck-subspace} gives
\[
    \sigma_{\ker W}
    =|\mathrm{GHZ}_p\rangle\langle\mathrm{GHZ}_p|,
    \qquad
    |\mathrm{GHZ}_p\rangle
    =\frac{1}{\sqrt p}\sum_{t\in\mathbb{F}_p}|t\rangle^{\otimes n}.
\]
Thus, no filtering is needed, and local measurement yields
$\log_2 p$ secret bits per bundle.
\end{IEEEproof}

For $p=2$, every admissible weight vector consists entirely
of ones. Thus, any two-terminal subset gives a common
separable bipartition, ruling out activation in this family.

For a stronger activation example, take $n=4$, $p=3$,
and weight vectors
$w^{(1)}=(1,1,-1,-1), w^{(2)}=(1,-1,1,-1), w^{(3)}=(1,-1,-1,1).$
Every pair of sources shares a separable bipartition:
$14|23$, $13|24$, and $12|34$ for pairs $(1,2)$,
$(1,3)$, and $(2,3)$, respectively. Thus, every individual
source and every pair has zero conference key capacity.
However, $WW^\top=I_3$ over $\mathbb{F}_3$, so
$\operatorname{rank}_{\mathbb{F}_3}W=3$.
By Thm.~\ref{thm:activation}, the three sources jointly yield a pure qutrit
GHZ state deterministically, achieving at least
$\log_2 3$ secret bits per bundle (Fig.~\ref{fig:key-beyond-entropy}(b)).

\section{Conclusion}

We use zero-sum combinatorics to resolve two conjectures on
genuinely entangled stabilizer subspaces and characterize
conference key distillability from 
distance-two stabilizer codes. Our local GHZ distillation
protocol extends to products of such sources, providing
an exact activation criterion and revealing the operational
significance of commutation rank. In the full-rank case,
GHZ extraction is deterministic. Remarkably, three sources
with zero individual and pairwise key capacity can jointly
yield a perfect qutrit GHZ state.

\clearpage

\section{AI Use Acknowledgment}

Our paper is a result of several rounds of human interaction with an AI
and not generated by either solely humans or solely AI.
First, the authors wrote up the main problem statement and initial solutions and fed those into
OpenAI Codex (GPT-6) to start a conversation 
that led to the final write-up. In the process of
checking our proofs, OpenAI Codex (GPT-6) was used to
rewrite and extend some of the initial arguments.
Specifically, for sources satisfying the equivalent conditions
of Thm.~\ref{thm:key}, OpenAI Codex (GPT-6) assisted in improving the
achievable lower bound on conference key capacity from
$p^{2-n}$ to $2^{2-n}$ (where $n$ is the number of terminals).
Then, the authors significantly rewrote the paper
in order to improve readability. Finally, OpenAI Codex (GPT-6) was used
to assist with proof checking and to generate the TikZ illustration in Fig.~\ref{fig:key-beyond-entropy}.

\bibliographystyle{IEEEtran}
\bibliography{references}

\end{document}